%% file: main.tex
\documentclass[letterpaper]{article} 
\usepackage{aaai2027}  
\usepackage[hyphens]{url}  
\usepackage{graphicx} 
\usepackage{natbib}  
\usepackage{caption} 
\usepackage{algorithm}
\usepackage{algorithmic}

\usepackage{amsthm}
\newtheorem{lemma}{Lemma}

\usepackage{newfloat}
\usepackage{listings}
\DeclareCaptionStyle{ruled}{labelfont=normalfont,labelsep=colon,strut=off} 
\floatstyle{ruled}
\newfloat{listing}{tb}{lst}{}
\floatname{listing}{Listing}
\usepackage{multirow}
\usepackage{amsmath}
\usepackage{makecell}
\usepackage{subfigure}
\usepackage{enumitem}
\usepackage{amssymb}

\usepackage{booktabs}
\newcommand{\method}{FUSE}

\title{FUSE: From Discrete to Continuous Attribute Unlearning in Recommender Systems}
\author{
Yuyuan Li\textsuperscript{\rm 1},
Kaixiang Li\textsuperscript{\rm 1},
Xiaohua Feng\textsuperscript{\rm 2},
Junjie Fang\textsuperscript{\rm 1},
Jiaming Zhang\textsuperscript{\rm 2},
Bowen Li\textsuperscript{\rm 1},
Tianyu Du\textsuperscript{\rm 2},
Qiang Zhao\textsuperscript{\rm 1}\corresponding
}
\affiliations{
\textsuperscript{\rm 1}Hangzhou Dianzi University\\
\textsuperscript{\rm 2}Zhejiang University
}

\begin{document}

\input{paper.tex}

\clearpage

\input{appendix}
\end{document}

%% file: paper.tex
\maketitle

\begin{abstract}
Recommender systems learn user representations from historical interactions, but these representations may encode sensitive attributes and expose users to attribute inference attacks.
Attribute unlearning offers a potential mitigation strategy, but existing methods mainly target discrete attributes and formulate leakage as categorical inference.
Our empirical studies show that this discrete view is limited, as adversaries can infer continuous attributes from user representations.
This motivates continuous attribute unlearning, where sensitive information manifests as continuous variation rather than class category.
However, directly extending discrete unlearning methods faces two challenges: i) eliminating class separability is insufficient, since continuous attributes can be recovered through implicit functional mappings; and ii) disrupting these mappings severely distorts embedding structures and impairs recommendation performance.
To address these challenges, we propose \method{}, a unified attribute unlearning framework for both discrete and continuous attributes.
Specifically, we suppress attribute-induced local geometry, weakening exploitable functional mappings through a unified geometric formulation, thereby addressing CH1.
By preserving the geometry underlying original recommendation ranking, we limit representation distortion to maintain recommendation performance, thereby addressing CH2.
Experiments on four real-world datasets show that \method{} achieves effective continuous attribute unlearning, remains compatible with discrete attribute unlearning, and strikes a favorable trade-off between unlearning effectiveness and recommendation utility.
\end{abstract}

\begin{links}
\link{Extended version}{https://arxiv.org/abs/2901.00001}
\end{links}

\input{1_introduction}

\input{2_related_works}

\input{3_preliminaries}

\input{4_method}

\input{5_experiments}

\input{6_conclusion}

\input{ackonwledgements}

\bibliography{main}

%% file: 1_introduction.tex
\section{Introduction}\label{sec:intro}

Recommender systems play a pivotal role in modern applications, enabling personalized suggestions based on users' historical interactions and preference patterns~\cite{lops2011content,khusro2016recommender, zang2022survey}.
However, their reliance on interaction histories raises substantial privacy concerns, as user representations may inadvertently encode sensitive personal attributes~\cite{calandrino2011you, yu2026energymamba}.
Meanwhile, privacy regulations such as the General Data Protection Regulation grant users the right to data removal, making effective removal mechanisms increasingly necessary in recommender systems~\cite{protection2018general}.
To this end, researchers have explored machine unlearning as a promising solution~\cite{bourtoule2021machine, xu-etal-2025-videoeraser}.

Existing studies on machine unlearning in recommender systems have primarily focused on input unlearning, which aims to remove the influence of specific users, items, or interaction records from the trained model~\cite{chen2022recommendation,li2024survey}.
However, input unlearning alone is insufficient for privacy protection against attribute leakage, since sensitive attributes may still be implicitly encoded in user embeddings through historical interaction patterns.
This concern is supported by prior studies on attribute inference attacks (AIA), which show that adversaries can effectively infer sensitive attributes from user representations even when such attributes are not explicitly provided as model inputs~\cite{beigi2020privacy,wu2020joint,zhang2021graph}.
Such leakage is precisely what attribute unlearning is designed to address: it treats the sensitive attribute inferred from learned representations as the target to be unlearned~\cite{li2023making}.

%
%

Existing attribute unlearning methods mainly follow adversarial training or distribution alignment paradigms~\cite{ganhor2022unlearning,chen2024post,feng2025raid, yu2026trustenergy, huang2026dacri}.
Although these methods differ in whether they are applied during or after training, they have been largely developed and evaluated under discrete attribute settings~\cite{feng2025plug, xiao2026yang, yu2025lego, du2024remasker}.
In contrast, \textbf{continuous attributes} cover a broad range of privacy-sensitive user information (illustrated in Appendix~A of the extended version).
Our empirical findings further show that such attributes can be reliably inferred from user representations, revealing a broader form of leakage beyond conventional discrete labels.
This motivates us to investigate attribute unlearning for continuous attributes, an emerging yet challenging problem.
We therefore formalize continuous attribute inference attacks (CAIA), where an adversary infers real-valued attributes from user representations.
Extending attribute unlearning from discrete to continuous attributes introduces several fundamental challenges (illustrated in Appendix~A of the extended version):
\textbf{CH1}: Current approaches typically aim to eliminate class separability to achieve attribute unlearning.
However, continuous attributes correspond to an implicit functional mapping encoded in user embeddings.
Even when class separability is reduced to the level of random guessing, adversaries may still reconstruct sensitive information by exploiting this underlying mapping.
\textbf{CH2}: Directly optimizing for the removal of such an implicit functional mapping can severely disrupt the structure of user embeddings, leading to representation collapse and consequently degrading recommendation performance.

To address these challenges, we propose \method{}, a uni\textbf{F}ied attribute \textbf{U}nlearning framework for continuou\textbf{S} and discret\textbf{E} sensitive attributes.
The key idea is to characterize continuous attribute leakage as attribute-induced local geometry, suppress this geometry through a kernelized objective, and preserve recommendation-critical hidden representations.
For \textbf{CH1}, we construct a continuous attribute kernel to capture pairwise attribute proximity, and introduce a kernelized rate-distortion objective that increases representation variation among users with similar sensitive attributes.
This weakens the implicit functional mapping that continuous-attribute adversaries can exploit.
For \textbf{CH2}, we preserve the geometry underlying the original recommendation ranking, thereby limiting disruption to user embeddings and maintaining ranking performance.
Notably, our proposed kernelized formulation provides a unified geometric view of attribute unlearning: continuous attributes are modeled through soft attribute neighborhoods, while discrete attributes can be regarded as a special case with block-wise kernels.
%
%
The main contributions of this paper are summarized as follows:

\begin{itemize}[leftmargin=*]\setlength{\itemsep}{0pt}
    \item We reveal that user representations in recommender systems can leak continuous sensitive attributes, 
    and propose \method{}, a continuous attribute unlearning framework, which suppresses attribute-induced local geometry while preserving recommendation structure.
    \item For \textbf{CH1}, we construct a continuous attribute kernel and optimize a kernelized rate-distortion objective to disrupt attribute-induced local geometry, thereby weakening adversary-exploitable implicit mappings.
    %
    \item For \textbf{CH2}, we introduce a ranking-aware preservation objective that preserves the geometry underlying the original recommendations during unlearning, thereby maintaining recommendation performance.
    \item Extensive experiments on four real-world datasets demonstrate that continuous sensitive attributes can be effectively inferred from user representations, while \method{} achieves a favorable balance between unlearning effectiveness and recommendation performance.
\end{itemize}

%

%% file: 2_related_works.tex
\section{Related Work}\label{sec:relate}

\subsection{Attribute Inference Attacks}

Attribute inference attacks (AIA) infer users' private attributes %
from exposed information. Beyond recommendation, users' social connections %
and behavioral records can expose sensitive attributes~\cite{gong2016you, pmlr-v306-li26d}, while %
adversarial perturbations can reduce such inference risks~\cite{jia2018attriguard, gan2026gft}. %
Early attacks on recommender systems %
primarily exploited observable user profiles. User ratings can %
reveal sensitive attributes such as gender~\cite{weinsberg2012blurme, liu2026toolgate, he2026semantic}, while actively %
selected queries can further improve demographic inference, including %
for cold-start users~\cite{bhagat2014recommending,sun2017inferring, du2021cert}.

With modern recommendation models, the attack surface has expanded %
from explicit user profiles to learned representations~\cite{beigi2020privacy,wu2020joint}. %
Recommendation outputs provide another source of private-attribute %
leakage~\cite{zhang2021graph}. Existing attacks can thus be broadly grouped by %
the information exposed to attackers. Profile-based attacks infer %
private attributes from ratings, interactions, or other observable %
behaviors, whereas representation-based attacks exploit learned user %
embeddings or recommendation outputs. These studies demonstrate that %
recommendation models may encode sensitive information in user %
representations even without explicit attribute inputs.

Existing AIA research predominantly formulates inference as classification over discrete labels such as gender, occupation, and age groups, often discretizing numerical attributes before prediction. The recoverability of their original continuous values from user representations therefore remains underexplored. We investigate continuous attribute inference attacks, where adversaries directly infer continuous sensitive attributes from learned representations.

\subsection{Recommendation Attribute Unlearning}

To mitigate AIA risks, attribute unlearning methods have been %
proposed to protect sensitive attributes in user representations. %
Related feature-unlearning studies remove explicit input attributes from learned %
representations~\cite{guo2022efficient, StyleTailor}. This problem has also been studied for %
generative models~\cite{moon2023feature} and for jointly removing features and %
labels~\cite{warnecke2023machine}. Differential-privacy defenses instead perturb %
collaborative representations without targeting a specific attribute~\cite{zhu2016differential}. %
Existing methods can be categorized by when unlearning occurs. %
In-training methods jointly optimize recommendation and attribute protection %
using the original training data. An adversarial discriminator was %
introduced into MultVAE~\cite{ganhor2022unlearning} to remove sensitive information from %
latent representations. AdvX~\cite{escobedo2024simultaneous} assigns an adversarial objective to %
each protected attribute for simultaneous multiple-attribute unlearning. RAID~\cite{feng2025raid} %
aligns attribute-conditioned distributions to retain recommendation quality during %
training. Post-training methods perform unlearning after model training. %
Early methods align embedding distributions for binary~\cite{li2023making} and %
multi-class attributes~\cite{chen2024post}. PAU~\cite{feng2025plug} uses a pluggable erasure module %
for dynamically updated unlearning requests. LEGO~\cite{yu2025lego} calibrates and %
combines embeddings to support flexible multiple-attribute unlearning.

Despite these advances, existing methods generally define sensitive attributes as discrete classes or discretize numerical values, and thus focus on suppressing classifiers or aligning class-conditional distributions rather than continuous functional mappings. AdvX considers continuous attributes, but its reported experiments do not demonstrate effective continuous unlearning. Our work extends recommendation attribute unlearning to continuous attributes while retaining compatibility with discrete ones.

%% file: 3_preliminaries.tex
\section{Preliminaries}\label{sec:pre}
\subsection{Attribute Inference Setting}
\label{sec:attack_setting}

We study a gray box attribute inference setting in which an attacker predicts private user attributes from exposed user embeddings.
The attacker cannot access the complete recommendation model or the original training data, but can observe a subset of user embeddings with their corresponding attribute annotations.
Based on these exposed samples, the attacker trains an inference model on a shadow dataset and applies it to target users.
This setting represents practical privacy risks when only partial model information is available to the attacker.

Let $\mathbf{U}=[\boldsymbol{u}_{1},\ldots,\boldsymbol{u}_{m}]^{\top}\in\mathbb{R}^{m\times d}$ denote the user embedding matrix, where $m$ is the number of users, $d$ is the embedding dimension, and $\boldsymbol{u}_{i}\in\mathbb{R}^{d}$ is the embedding of user $i$.
Each user is associated with a private attribute to be unlearned.
For categorical attributes, the private attribute of user $i$ is denoted by $a_i\in\{1,\ldots,k\}$, where $k$ is the number of attribute categories, and the attacker predicts the corresponding attribute label from $\boldsymbol{u}_{i}$.
For continuous attributes, the private attribute is denoted by $\boldsymbol{a}_{i}\in\mathbb{R}^{q}$, where $q$ is the attribute dimension, and the attacker may infer it through regression, ranking, or neighborhood based prediction.
Attribute unlearning therefore aims to transform the original embedding matrix $\mathbf{U}$ into an erased representation $\mathbf{U}^{\mathrm e}=[\boldsymbol{u}^{\mathrm e}_{1},\ldots,\boldsymbol{u}^{\mathrm e}_{m}]^{\top}\in\mathbb{R}^{m\times d}$, such that private attributes become difficult to infer while the information needed for recommendation is preserved.

\subsection{Rate Distortion}
\label{sec:rate_distortion}

To characterize the geometry of user representations, we use rate distortion to measure the compactness of a representation set~\cite{cover1999elements}.
A compact set requires fewer bits for encoding, whereas a more dispersed set requires a larger encoding cost.
Since the underlying distribution of learned embeddings is generally unknown, we adopt a finite-sample estimate based on lossy data coding~\cite{ma2007segmentation}.

Let $\mathbf{Z}=[\boldsymbol{z}_{1},\ldots,\boldsymbol{z}_{m}]^{\top}\in\mathbb{R}^{m\times d}$ denote a representation matrix.
Given a distortion precision $\epsilon$, the number of bits required to encode finite samples from a subspace distribution is estimated as
\begin{equation}
    \mathcal{L}(\mathbf{Z},\epsilon)
    =
    \left(\frac{m+d}{2}\right)
    \log\det
    \left(
    \mathbf{I}_{m}
    +
    \frac{d}{m\epsilon^{2}}
    \mathbf{Z}\mathbf{Z}^{\top}
    \right),
    \label{eq:pre-l}
\end{equation}
where $\mathbf{I}_{m}$ is the $m\times m$ identity matrix.
The average encoding rate per sample is
\begin{equation}
    \mathcal{R}(\mathbf{Z},\epsilon)
    =
    \frac{1}{2}
    \log \operatorname{det}
    \left(
    \mathbf{I}_{m}
    +
    \frac{d}{m\epsilon^{2}}
    \mathbf{Z}\mathbf{Z}^{\top}
    \right).
    \label{eq:pre-r}
\end{equation}
A smaller $\mathcal{R}(\mathbf{Z},\epsilon)$ indicates a more compact representation space, whereas a larger value indicates a greater intrinsic volume, following the coding-rate view of representation geometry~\cite{yu2020learning, HyperGait}.
In the following sections, this quantity is used to regulate changes in representation geometry during attribute unlearning.

%% file: 4_method.tex
\section{Methodology}
\label{sec:methodology}

\subsection{Continuous Attribute Recoverability}
\label{sec:caia-analysis}

\textbf{Continuous recoverability.}
We characterize continuous attribute recoverability using the
absolute error adopted in our evaluation. Let
$\mathbf{u}\in\mathbb{R}^{d}$ be a user embedding and
$a\in\mathbb{R}$ its continuous sensitive attribute. We define the
information contributed by the embedding through the MAE
recoverability gap
\begin{equation}
    \Delta_{\mathrm{MAE}}
    =
    \min_{c\in\mathbb{R}}\mathbb{E}|a-c|
    -
    \inf_{g}\mathbb{E}|a-g(\mathbf{u})|
    \geq 0 .
    \label{eq:mae-recoverability}
\end{equation}
The first term is attained by a median $\tilde{a}$ of $a$ and
represents the optimal constant prediction without user-specific
information. The second is attained by a conditional median
$m(\mathbf{u})\in\operatorname{Med}(a\mid\mathbf{u})$ and represents
the best prediction available from the embedding, where the
infimum ranges over measurable predictors. Hence,
$\Delta_{\mathrm{MAE}}>0$ precisely indicates that an attacker can
use $\mathbf{u}$ to outperform the no-information median predictor.

\textbf{Limitation of discrete unlearning.}
Let $y=q(a)$ denote a discrete label obtained by partitioning the
continuous attribute. Removing dependence between $y$ and
$\mathbf{u}$ removes predictive information about the discretized
attribute, while variations of $a$ within each class may remain
encoded in the representation. These residual variations can cause
$m(\mathbf{u})$ to vary across users and the recoverability gap in
Eq.~\eqref{eq:mae-recoverability} to remain positive even after
discrete prediction reaches chance level. This explains why
eliminating class separability alone is insufficient: a regressor
may still recover the within-class ordering or variation of
the original continuous attribute.

\begin{figure*}[t]
    \centering
    \includegraphics[width=\textwidth]{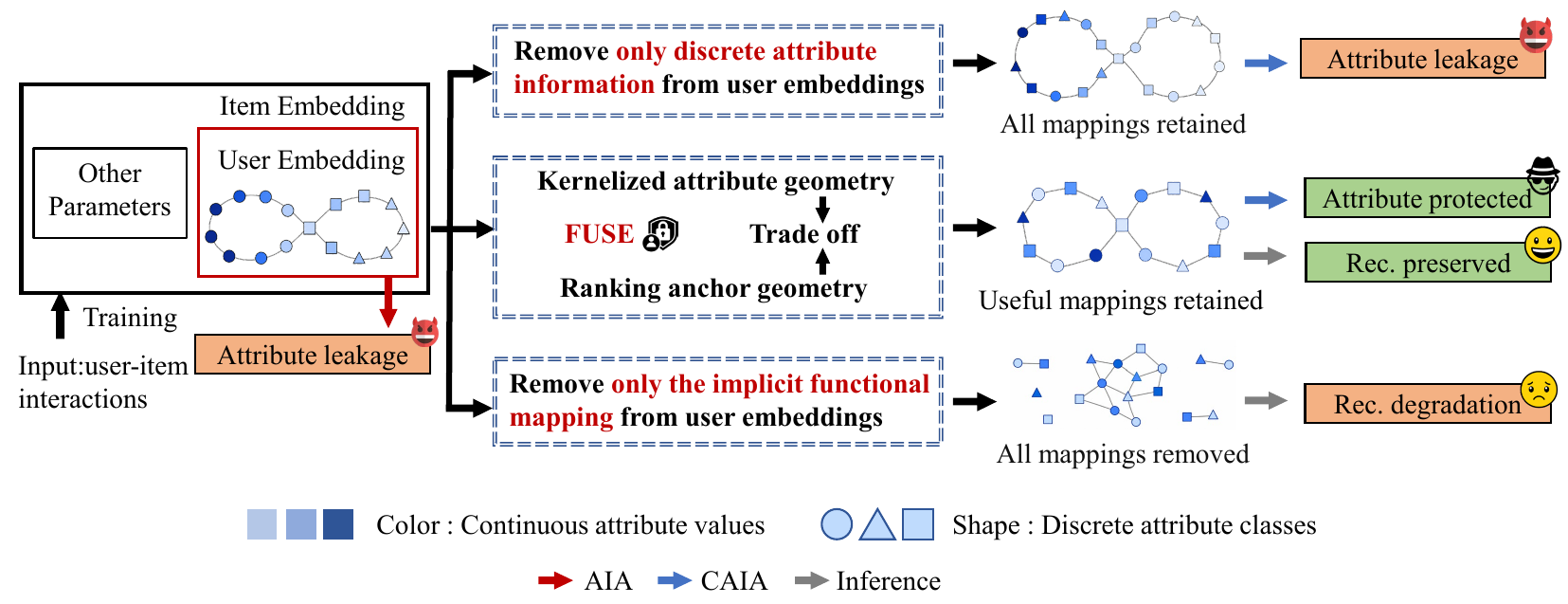}
    \caption{Overview of \method{}. Node shapes, colors, and geometric structure represent discrete attribute classes, continuous attribute values, and recommendation information, respectively. Discrete attribute unlearning removes class information but leaves continuous mappings exploitable, whereas direct mapping removal also destroys useful recommendation structures. \method{} suppresses attribute-induced geometry while preserving ranking-relevant structures, thereby balancing attribute protection and recommendation utility.}
    \label{fig:method-overview}
\end{figure*}

\textbf{Implication for \method{}.}
The analysis above identifies the desired outcome of continuous
attribute unlearning: the erased representation should provide no
predictive advantage over the optimal constant predictor.
\method{} pursues this outcome at the representation level.
Continuous dependence can appear as attribute-aligned local
geometry, where similar sensitive values correspond to regular
neighborhoods that a flexible regressor can exploit even without
separable classes. Section~4.2 uses an attribute kernel to identify
and suppress these relations, rather than optimizing for a
particular discretization. Section~4.3 then preserves hidden
representations tied to the original top-ranked items to limit
unnecessary disruption to recommendation-critical structures.
Figure~\ref{fig:method-overview} summarizes the resulting
geometry-based unlearning process.

\subsection{Attribute-induced Geometry Unlearning}
\label{sec:attribute_unlearning}

\textbf{Local leakage.}
To address CH1, \method{} treats sensitive attribute leakage as an attribute-induced geometry problem.
\method{} selectively weakens the local embedding relations that reveal the target attribute.
Users with nearby  attribute values may form stable neighborhoods or correlations in the embedding space.
If these relations remain after unlearning, continuous attribute attackers can still exploit them even when coarse attribute categories become indistinguishable.

\textbf{Kernel view.}
\method{} constructs an attribute kernel matrix $\mathbf{K}^{a}\in\mathbb{R}^{m\times m}$, where each element measures sensitive attribute similarity between two users.
For continuous attributes, we use a Gaussian kernel to characterize gradual attribute proximity.
For categorical attributes, the same formulation reduces to an indicator kernel:
\begin{equation}
    K^{a}_{ij}
    =
    \begin{cases}
    \exp
    \left(
    -
    \dfrac{
    \left\|
    \boldsymbol{a}_{i}
    -
    \boldsymbol{a}_{j}
    \right\|_{2}^{2}
    }{
    2\sigma^{2}
    }
    \right),
    & \text{continuous attribute},\\
    \mathbb{I}(a_i=a_j),
    & \text{categorical attribute}.
    \end{cases}
    \label{eq:method-attribute-kernel}
\end{equation}
Here, $\boldsymbol{a}_{i}$ and $\boldsymbol{a}_{j}$ denote the sensitive attributes of users $i$ and $j$, and $\sigma$ controls the neighborhood scale.
A larger kernel value indicates greater proximity in the attribute space and assigns greater importance to the corresponding embedding relation.
The Gaussian kernel therefore induces soft attribute neighborhoods, whereas the indicator kernel forms block neighborhoods among users sharing the same label.
This formulation enables \method{} to model continuous attributes while retaining categorical attributes as a special case.

\textbf{Geometry erasure.}
To prevent trivial scale expansion, define the normalization operator
$\mathcal{P}(\mathbf{X})=\sqrt{m}\mathbf{X}/\|\mathbf{X}\|_{F}$ and let
$\mathbf{U}^{\mathrm e}=\mathcal{P}(f_{\phi}(\mathbf{U}))$ denote the erased user embeddings.
The Gram matrix $\mathbf{U}^{\mathrm e}(\mathbf{U}^{\mathrm e})^{\top}$ captures pairwise embedding correlations.
\method{} couples this embedding geometry with the sensitive attribute geometry through the Hadamard product, such that $\mathbf{K}^{a}$ emphasizes the embedding relations associated with similar sensitive attributes.
Let $\rho=d/(m\epsilon^{2})$.
We define the kernelized rate distortion objective as
\begin{equation}
    \mathcal{R}_{a}
    \left(
    \mathbf{U}^{\mathrm e},
    \epsilon
    \mid
    \mathbf{K}^{a}
    \right)
    =
    \frac{1}{2}
    \log\det
    \left(
    \mathbf{I}_{m}
    +
    \rho
    \left(
    \mathbf{U}^{\mathrm e}
    (\mathbf{U}^{\mathrm e})^{\top}
    \odot
    \mathbf{K}^{a}
    \right)
    \right).
    \label{eq:method-kernelized-rd}
\end{equation}
Maximizing Eq.~\eqref{eq:method-kernelized-rd} increases representation variation among users with nearby sensitive attribute values.
Consequently, attribute proximity no longer induces stable and predictable embedding relations.
This objective focuses on the local geometry most aligned with the target attribute, thereby weakening the implicit functional mapping exploited by continuous attribute attackers.

\textbf{Scalable optimization.}
Directly optimizing Eq.~\eqref{eq:method-kernelized-rd} requires repeated log determinant computation in the user dimension $m$, which is expensive for large user sets.
We approximate $\mathbf{K}^{a}$ using its leading $r$ spectral components and write
$\mathbf{K}^{a}_{r}
=
\mathbf{B}_{r}\mathbf{B}_{r}^{\top}$.
Let $\mathbf{Z}_{r}\in\mathbb{R}^{m\times dr}$ denote the corresponding Kronecker feature matrix, whose $i$-th row is
$\boldsymbol{u}^{\mathrm e}_{i}\otimes\boldsymbol{b}_{i}$, where $\boldsymbol{b}_{i}$ is the $i$-th row of $\mathbf{B}_{r}$.
This construction converts the Hadamard coupled geometry in Eq.~\eqref{eq:method-kernelized-rd} into an ordinary Gram matrix.
Applying the matrix determinant lemma yields the computable objective
\begin{equation}
    \mathcal{R}_{r}
    \left(
    \mathbf{U}^{\mathrm e},
    \epsilon
    \right)
    =
    \frac{1}{2}
    \log\det
    \left(
    \mathbf{I}_{dr}
    +
    \rho
    \mathbf{Z}_{r}^{\top}
    \mathbf{Z}_{r}
    \right).
    \label{eq:method-low-rank-feature-rd}
\end{equation}
Eq.~\eqref{eq:method-low-rank-feature-rd} replaces the determinant over the $m\times m$ user geometry with one over the $dr\times dr$ feature geometry.
When $dr\ll m$, this substantially reduces the computational cost while retaining the attribute geometry captured by Eq.~\eqref{eq:method-kernelized-rd}.
The intermediate construction and detailed derivation are provided in Appendix~B.

\textbf{Unlearning objective.}
By construction, $\left\|\mathbf{U}^{\mathrm e}\right\|_{F}^{2}=m$.
Using the computable objective in Eq.~\eqref{eq:method-low-rank-feature-rd}, the final unlearning loss is
\begin{equation}
    \mathcal{L}_{\mathrm{unl}}(\phi)
    =
    -
    \mathcal{R}_{r}
    \left(
    \mathbf{U}^{\mathrm e},
    \epsilon
    \right).
    \label{eq:method-unlearning-loss}
\end{equation}
Here, $\mathbf{Z}_{r}$ is constructed from the normalized erased embeddings
$\mathbf{U}^{\mathrm e}$ and the fixed spectral factor
$\mathbf{B}_{r}$.
The negative sign converts rate distortion maximization into a minimization objective.
During optimization, the original recommender remains fixed, the attribute kernel and its spectral factors are computed once for the current unlearning request, and only $\phi$ is updated.

\subsection{Recommendation-aware Structure Preservation}
\label{sec:recommendation_preservation}

\textbf{Preservation scope.}
To address CH2, \method{} preserves recommendation-critical structures inside the frozen recommender.
A straightforward strategy would constrain the global geometry of erased embeddings, but this is unsuitable for two reasons.
First, global geometry may include the same attribute-induced neighborhoods that the unlearning objective should remove.
Second, recommendation quality is ultimately determined by user-item interactions and the induced ranked list, rather than by the overall user-embedding geometry alone.
Therefore, \method{} preserves only the structures that most affect top-ranked recommendation results.

\textbf{Top items.}
Before optimizing the erasure module, \method{} accesses the original recommender once and caches, for each user $u\in\mathcal{U}$, the top-$K$ items $\{i_{u,k}\}_{k=1}^{K}$.
These items serve as recommendation anchors because they are the items that most directly determine the user's observed ranking quality.
\method{} also caches the corresponding hidden representations and assigns NDCG-aware importance weights to the anchors.
This design avoids repeatedly querying updated recommendation lists during optimization, and it makes the preservation target stable under the frozen recommender.

\textbf{Hidden anchors.}
Let $H(\cdot;\Theta)$ denote the hidden representation function of the frozen recommender, where $\Theta$ and the item embeddings remain fixed.
Let $\boldsymbol{u}^{\mathrm e}_{u}$ denote the $u$-th row of $\mathbf{U}^{\mathrm e}$.
For user $u$ and item $i$, define
\begin{equation}
    h^{0}(u,i)
    =
    H(\boldsymbol{u},\boldsymbol{v}_{i};\Theta),
    \quad
    h_{\phi}(u,i)
    =
    H(\boldsymbol{u}^{\mathrm e}_{u},\boldsymbol{v}_{i};\Theta).
    \label{eq:method-hidden-representation}
\end{equation}
The preservation term compares hidden representations inside the same frozen recommender: $h^{0}(u,i)$ is produced by the original user embedding, whereas $h_{\phi}(u,i)$ is produced by the erased user embedding.
Only the erasure parameter $\phi$ is updated; the recommendation model and item embeddings are unchanged.

\textbf{Ranking weights.}
For each cached item $i_{u,k}$, \method{} assigns an NDCG-aware weight according to its original rank and relevance:
\begin{equation}
    \alpha_{u,k}
    =
    \frac{
    2^{\operatorname{rel}_{u,k}}-1
    }{
    \log_{2}(k+1)
    },
    \quad
    \widetilde{\alpha}_{u,k}
    =
    \frac{
    \alpha_{u,k}
    }{
    \sum_{s=1}^{K}\alpha_{u,s}+\delta
    }.
    \label{eq:method-ndcg-weight}
\end{equation}
The relevance score $\operatorname{rel}_{u,k}$ is determined by the implicit-feedback relevance of item $i_{u,k}$.
Since NDCG emphasizes highly ranked relevant items, this weighting imposes stronger preservation constraints on the items that have larger influence on ranking quality.

\textbf{Preservation loss.}
The recommendation preservation loss is formulated as
\begin{equation}
    \mathcal{L}_{\mathrm{rec}}(\phi)
    =
    \frac{1}{|\mathcal{U}|}
    \sum_{u\in\mathcal{U}}
    \sum_{k=1}^{K}
    \widetilde{\alpha}_{u,k}
    \left\|
    h_{\phi}(u,i_{u,k})
    -
    h^{0}(u,i_{u,k})
    \right\|_{2}^{2}.
    \label{eq:method-struct-loss}
\end{equation}
This term penalizes hidden-representation drift on cached top-$K$ items, preventing the erasure module from excessively changing recommendation-critical structures.
Compared with global embedding preservation, it is more targeted: it protects ranking anchors while avoiding unnecessary constraints on all user-user relations.

\textbf{Final training.}
The final optimization objective is
\begin{equation}
    \min_{\phi}
    \mathcal{L}_{\mathrm{unl}}(\phi)
    +
    \lambda
    \mathcal{L}_{\mathrm{rec}}(\phi),
    \label{eq:method-final-optimization}
\end{equation}
where $\lambda$ controls the trade-off between attribute unlearning and recommendation preservation.
Throughout training, the original recommender remains frozen and only the erasure module is optimized.
The learned module, followed by the same normalization operator $\mathcal{P}$, can then be plugged into the recommender for downstream recommendation with erased user representations.

\begin{algorithm}[tb]
\caption{Training Procedure of \method{}}
\label{alg:erasure-training}
\raggedright
\textbf{Input}: Selected user-embedding parameters $\mathbf{U}$ from
the trained recommender
$\mathcal{M}=(\mathbf{U},\mathbf{V},\Theta)$; target attributes
$\{\boldsymbol{a}_{u}\}_{u\in\mathcal{U}}$;
$E,K,r,\sigma,\epsilon,\lambda,\eta$\\
\textbf{Output}: Erasure module $f_{\phi}$ and erased embeddings
$\mathbf{U}^{\mathrm e}$
\begin{algorithmic}[1]
\STATE \textit{One-time preparation}
\STATE Freeze $\mathbf{U}$, $\mathbf{V}$, and $\Theta$;
initialize $\phi$
\STATE Construct $\mathbf{K}^{a}$ from
$\{\boldsymbol{a}_{u}\}_{u\in\mathcal{U}}$ and obtain
$\mathbf{K}^{a}_{r}=\mathbf{B}_{r}\mathbf{B}_{r}^{\top}$
\FOR{each user $u\in\mathcal{U}$}
    \STATE Cache original ranking anchors
    $\mathcal{I}^{0}_{u}=(i_{u,1},\ldots,i_{u,K})$
    \STATE Cache $\{h^{0}(u,i_{u,k}),
    \widetilde{\alpha}_{u,k}\}_{k=1}^{K}$
\ENDFOR
\STATE \textit{Iterative erasure-module training}
\FOR{$e=1$ to $E$}
    \STATE $\mathbf{U}^{\mathrm e}\leftarrow
    \mathcal{P}(f_{\phi}(\mathbf{U}))$
    \STATE Construct $\mathbf{Z}_{r}$ from
    $\mathbf{U}^{\mathrm e}$ and the fixed $\mathbf{B}_{r}$
    \STATE Compute attribute-geometry loss
    $\mathcal{L}_{\mathrm{unl}}=-\mathcal{R}_{r}(\mathbf{U}^{\mathrm e},\epsilon)$
    \STATE Compute $\mathcal{L}_{\mathrm{rec}}$ using only the cached anchors,
    representations, and weights
    \STATE $\phi\leftarrow
    \phi-\eta\nabla_{\phi}(\mathcal{L}_{\mathrm{unl}}+\lambda\mathcal{L}_{\mathrm{rec}})$
\ENDFOR
\STATE \textbf{return} $f_{\phi}$ and
$\mathbf{U}^{\mathrm e}=\mathcal{P}(f_{\phi}(\mathbf{U}))$
\end{algorithmic}
\end{algorithm}

%% file: 5_experiments.tex
\section{Experiments}
\label{sec:exp}

\subsection{Experimental Setup}
\label{sec:exp_settings}

\subsubsection{Datasets.}
We use four real-world recommendation datasets containing user-item interactions and continuous user attributes:
\begin{itemize}[leftmargin=*]
    \item \textbf{ML-100K}: A movie recommendation dataset containing 100,000 ratings from 943 users on 1,682 movies, together with demographic information such as age, gender, and occupation~\cite{harper2015movielens}.
    \item \textbf{LFM-2B}: A large-scale music recommendation dataset containing listening records and user profile information. We use a subset with 9,956 users, approximately 705,670 items, and 16,998,974 interactions~\cite{schedl2022lfm2b}.
    \item \textbf{Last.fm-360K}: A music recommendation dataset containing 17,559,530 user-artist interactions from 359,347 users, together with user profiles such as age, gender, and country~\cite{celma2010music}.
    \item \textbf{KuaiRec}: We use its small matrix, containing 4,676,570 interactions between 1,411 users and 3,327 videos~\cite{gao2022kuairec}, together with the phone-price feature from its 2026 supplementary release.
\end{itemize}

\subsubsection{Recommendation models.}
To evaluate the generality of \method{}, we use three representative recommendation models:
\begin{itemize}[leftmargin=*]
    \item \textbf{DMF}: Deep Matrix Factorization learns nonlinear user and item representations directly from interaction vectors and estimates user-item relevance through representation matching~\cite{xue2017deep}.
    \item \textbf{NCF}: Neural Collaborative Filtering models nonlinear user-item interactions by combining latent embeddings with neural networks~\cite{he2017neural}.
    \item \textbf{LightGCN}: A graph-based collaborative filtering model that learns user and item representations by propagating collaborative signals over the user-item graph~\cite{he2020lightgcn}.
\end{itemize}

\subsubsection{Unlearning methods.}
We compare \method{} with the original recommender and three attribute unlearning methods:
\begin{itemize}[leftmargin=*]
    \item \textbf{Original}: The recommendation model without attribute unlearning.
    \item \textbf{D2D}: A post-training method that aligns embedding distributions associated with different sensitive-attribute groups~\cite{chen2024post}.
    \item \textbf{PAU}: A pluggable erasure module optimized post-training via rate distortion objective~\cite{feng2025plug}.
    \item \textbf{AdvX}: An in-training method that introduces an attribute-specific adversarial objective into recommendation training~\cite{escobedo2024simultaneous}.
\end{itemize}

\subsubsection{Evaluation metrics.}
To enable consistent comparison across datasets, we evaluate
continuous attribute leakage using NMAE, calibrated such that the
no-information median predictor corresponds to 0.25.
Values below 0.25 indicate residual attribute leakage, reaching
0.25 indicates successful unlearning under the evaluated attack,
and values above 0.25 mean that the attacker performs worse than
the no-information baseline.
The formal definition of NMAE and the rationale for this calibration
are provided in Appendix~D.
We also map continuous targets and predictions into three
class-balanced bins and report BAcc and F1, with lower values
indicating less attribute leakage.
Recommendation utility is measured by HR@10 and NDCG@10.
All results use identical data partitions and model configurations and are averaged over ten runs; complete implementation details, ablations, and sensitivity analyses are provided in Appendix~C.

\subsection{Experimental Results}
\label{sec:exp_results}

\begin{table*}[t]
    \centering
    \footnotesize
    \setlength{\tabcolsep}{1pt}
    \begin{tabular}{lll ccccc ccccc ccccc}
        \toprule
        \multirow{2}{*}{Dataset} & \multirow{2}{*}{Attributes} & \multirow{2}{*}{Method}
        & \multicolumn{5}{c}{DMF}
        & \multicolumn{5}{c}{NCF}
        & \multicolumn{5}{c}{LightGCN} \\
        \cmidrule(lr){4-8} \cmidrule(lr){9-13} \cmidrule(lr){14-18}
        & & &
        NMAE & HR & NDCG & BAcc & F1
        & NMAE & HR & NDCG & BAcc & F1
        & NMAE & HR & NDCG & BAcc & F1 \\
        \midrule

        \multirow{5}{*}{ML-100K} & \multirow{5}{*}{Age} & Original
        & 0.114 & 0.152 & 0.084 & 0.671 & 0.623 
        & 0.114 & 0.161 & 0.083 & 0.581 & 0.576 
        & 0.114 & 0.169 & 0.083 & 0.564 & 0.601 \\ 
        & & D2D
        & 0.200 & \textbf{0.153} & 0.081 & 0.347 & \textbf{0.345} 
        & 0.187 & 0.156 & 0.080 & 0.385 & 0.398 
        & 0.174 & 0.162 & 0.075 & 0.426 & 0.416 \\ 
        & & PAU
        & 0.167 & 0.148 & 0.073 & 0.444 & 0.456 
        & 0.164 & 0.152 & 0.079 & 0.487 & 0.401 
        & 0.143 & 0.161 & 0.081 & 0.424 & 0.511 \\ 
        & & AdvX
        & 0.126 & 0.126 & 0.059 & 0.601 & 0.576 
        & 0.115 & 0.127 & 0.062 & 0.384 & 0.584 
        & 0.121 & 0.138 & 0.063 & 0.372 & 0.599 \\ 
        & & \method{}
        & \textbf{0.307} & 0.149 & \textbf{0.084} & \textbf{0.345} & 0.347 
        & \textbf{0.267} & \textbf{0.158} & \textbf{0.080} & \textbf{0.333} & \textbf{0.332} 
        & \textbf{0.249} & \textbf{0.165} & \textbf{0.081} & \textbf{0.333} & \textbf{0.350} \\ 
        \midrule

        \multirow{5}{*}{LFM-2B} & \multirow{5}{*}{Age} & Original
        & 0.117 & 0.021 & 0.010 & 0.704 & 0.582 
        & 0.140 & 0.029 & 0.014 & 0.426 & 0.356 
        & 0.142 & 0.032 & 0.018 & 0.414 & 0.330 \\ 
        & & D2D
        & 0.241 & 0.015 & 0.007 & 0.343 & 0.328 
        & 0.236 & 0.020 & 0.010 & \textbf{0.325} & 0.314 
        & 0.210 & 0.029 & 0.013 & 0.337 & 0.330 \\ 
        & & PAU
        & 0.156 & \textbf{0.018} & \textbf{0.010} & 0.486 & \textbf{0.301} 
        & 0.167 & 0.024 & 0.010 & 0.417 & \textbf{0.223} 
        & 0.166 & 0.031 & 0.015 & 0.409 & \textbf{0.235} \\ 
        & & AdvX
        & 0.116 & 0.016 & 0.008 & 0.612 & 0.482 
        & 0.152 & 0.022 & 0.011 & 0.418 & 0.339 
        & 0.156 & 0.024 & 0.012 & 0.418 & 0.324 \\ 
        & & \method{}
        & \textbf{0.268} & 0.017 & 0.009 & \textbf{0.333} & 0.346 
        & \textbf{0.307} & \textbf{0.026} & \textbf{0.014} & 0.327 & 0.331 
        & \textbf{0.334} & \textbf{0.031} & \textbf{0.016} & \textbf{0.319} & 0.318 \\ 
        \midrule

        \multirow{5}{*}{Last.fm-360K} & \multirow{5}{*}{Age} & Original
        & 0.122 & 0.112 & 0.056 & 0.542 & 0.557 
        & 0.121 & 0.104 & 0.054 & 0.530 & 0.522 
        & 0.113 & 0.096 & 0.050 & 0.548 & 0.548 \\ 
        & & D2D
        & 0.200 & 0.105 & 0.049 & 0.426 & 0.339 
        & 0.142 & 0.103 & 0.050 & 0.460 & 0.425 
        & 0.141 & \textbf{0.092} & \textbf{0.049} & 0.506 & 0.493 \\ 
        & & PAU
        & 0.116 & 0.104 & 0.049 & 0.539 & 0.539 
        & 0.140 & 0.101 & \textbf{0.054} & 0.485 & 0.424 
        & 0.162 & 0.092 & 0.048 & 0.497 & 0.427 \\ 
        & & AdvX
        & 0.183 & 0.096 & 0.044 & 0.401 & 0.377 
        & 0.120 & 0.088 & 0.037 & 0.482 & 0.470 
        & 0.123 & 0.073 & 0.037 & 0.551 & 0.549 \\ 
        & & \method{}
        & \textbf{0.277} & \textbf{0.110} & \textbf{0.053} & \textbf{0.341} & \textbf{0.306} 
        & \textbf{0.405} & \textbf{0.106} & 0.051 & \textbf{0.332} & \textbf{0.332} 
        & \textbf{0.365} & 0.091 & 0.047 & \textbf{0.336} & \textbf{0.341} \\ 
        \midrule

        \multirow{5}{*}{KuaiRec} & \multirow{5}{*}{Phone Price} & Original
        & 0.096 & 0.443 & 0.123 & 0.606 & 0.548 
        & 0.116 & 0.496 & 0.128 & 0.542 & 0.515 
        & 0.201 & 0.452 & 0.128 & 0.443 & 0.441 \\ 
        & & D2D
        & \textbf{0.262} & 0.401 & 0.109 & 0.367 & 0.366 
        & 0.172 & 0.443 & 0.101 & 0.407 & 0.401 
        & \textbf{0.422} & 0.400 & 0.109 & 0.336 & \textbf{0.331} \\ 
        & & PAU
        & 0.114 & \textbf{0.437} & 0.116 & 0.496 & 0.372 
        & 0.115 & 0.472 & 0.120 & 0.432 & 0.447 
        & 0.125 & \textbf{0.442} & 0.114 & 0.446 & 0.435 \\ 
        & & AdvX
        & 0.096 & 0.331 & 0.096 & 0.592 & 0.538 
        & 0.133 & 0.347 & 0.096 & 0.505 & 0.506 
        & 0.197 & 0.360 & 0.103 & 0.466 & 0.412 \\ 
        & & \method{}
        & 0.259 & 0.435 & \textbf{0.122} & \textbf{0.301} & \textbf{0.342} 
        & \textbf{0.307} & \textbf{0.484} & \textbf{0.128} & \textbf{0.334} & \textbf{0.333} 
        & 0.337 & 0.440 & \textbf{0.126} & \textbf{0.333} & 0.333 \\ 
        \bottomrule
    \end{tabular}
    \caption{Continuous attribute inference with XGBoost~\cite{chen2016xgboost} and recommendation performance across datasets and models; corresponding MLP~\cite{gardner1998artificial} attack results and HR@$k$ and NDCG@$k$ for $k\in\{5,15,20\}$ are reported in Appendix~C. HR and NDCG denote HR@10 and NDCG@10; higher is better for HR and NDCG, lower is better for NMAE, BAcc and F1. NMAE evaluates continuous prediction error, while BAcc and F1 are computed after mapping continuous predictions into three class-balanced bins. \textbf{Bold} marks the best result excluding Original.}
    \label{tab:overall_results}
\end{table*}

\paragraph{Continuous attribute unlearning.}
Table~\ref{tab:overall_results} shows Original consistently obtains NMAE values below 0.25, confirming that continuous sensitive attributes can be inferred from the original user embeddings. Although existing methods reduce attribute leakage in some settings, their NMAE often remains below this target, indicating that weakening category-level separability does not necessarily eliminate the underlying continuous mapping. In contrast, \method{} approximately reaches or exceeds the no-information baseline across all settings, with NMAE ranging from 0.249 to 0.405. For example, on Last.fm-360K with NCF, NMAE increases from 0.121 to 0.405, while BAcc decreases from 0.530 to 0.332. The binned metrics show similar stability across datasets and architectures, with BAcc and F1 generally remaining around the three-class random-guessing level of \(1/3\). These results support the central design of \method{}: suppressing attribute-induced local geometry weakens both continuous-value recoverability and the residual category-level structure, with stable behavior across recommendation models.

\paragraph{Recommendation performance.}
\method{} preserves recommendation utility while substantially weakening continuous attribute inference.
Across 12 settings, its average absolute decreases relative to Original are 0.0046 in HR@10 and 0.0017 in NDCG@10.
In representative settings, the changes are small: on ML-100K with NCF, HR@10 changes from 0.161 to 0.158 and NDCG@10 from 0.083 to 0.080; on KuaiRec with NCF, NDCG@10 remains unchanged at 0.128.
Although the magnitude of the change varies across datasets and models, \method{} generally maintains recommendation performance comparable to Original and the evaluated unlearning methods.
This stable trade-off is consistent with the intended role of preserving recommendation-critical ranking structures while removing attribute-induced geometry.

\paragraph{Compatibility with discrete attribute unlearning.}
We further evaluate discrete attribute unlearning using gender on two representative dataset-model combinations.
Table~\ref{tab:discrete_compatibility} reports attribute leakage using BAcc and recommendation utility using NDCG@5.
Across both settings, \method{} reduces BAcc toward the random-guessing level while retaining the recommendation performance of Original, demonstrating its compatibility with discrete attribute unlearning.

\begin{table}[t]
    \centering
    \footnotesize
    \setlength{\tabcolsep}{2.2pt}
    \begin{tabular}{lcccc}
        \toprule
        \multirow{2}{*}{Method}
        & \multicolumn{2}{c}{ML-100K / LightGCN}
        & \multicolumn{2}{c}{LFM-2B / DMF} \\
        \cmidrule(lr){2-3}\cmidrule(lr){4-5}
        & NDCG@5$\uparrow$ & BAcc$\downarrow$
        & NDCG@5$\uparrow$ & BAcc$\downarrow$ \\
        \midrule
        Original  & 0.061 & 0.641 & 0.008 & 0.672 \\

        D2D       & 0.055 & 0.511 & 0.007 & 0.509 \\
        PAU       & 0.054 & 0.498 & 0.008 & 0.512 \\
        AdvX      & 0.040 & 0.574 & 0.007 & 0.560 \\
        \method{} & 0.060 & 0.519&0.008 & 0.513 \\
        \bottomrule
    \end{tabular}
    \caption{Gender unlearning on ML-100K with LightGCN and LFM-2B with DMF.}
    \label{tab:discrete_compatibility}
\end{table}

\begin{figure}[t]
    \centering
    \includegraphics[width=\columnwidth]{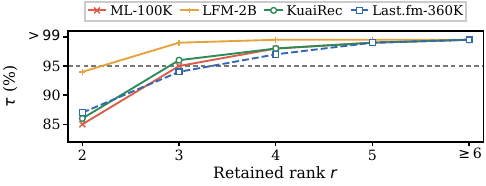}
    \caption{Approximation quality of the scalable rate-distortion objective under different retained ranks. $\tau$ measures the objective retained by the rank-$r$ approximation relative to the complete objective.}
    \label{fig:retention_wide}
\end{figure}

\paragraph{Approximation accuracy.}
Figure~\ref{fig:retention_wide} evaluates the scalable formulation in Section~\ref{sec:attribute_unlearning} under different retained ranks.
The retention ratio $\tau$ compares the rank-$r$ rate-distortion objective with its complete counterpart, with a higher value indicating a tighter approximation.
At $r=4$, the scalable objective retains at least 97\% of the complete objective across all four datasets.
This controlled approximation supports using $r=4$ to reduce the dimension of the log-determinant computation in subsequent experiments.

\begin{figure}[t]
    \centering
    \includegraphics[width=\columnwidth]{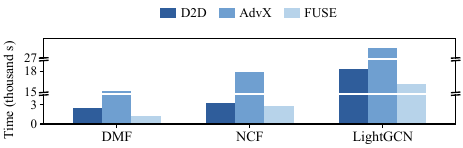}
    \caption{Efficiency of D2D, AdvX, and \method{} on Last.fm-360K (age) with DMF, NCF, and LightGCN. Lower is better.}
    \label{fig:time}
\end{figure}

\paragraph{Efficiency.}
Figure~\ref{fig:time} compares the runtime of D2D, AdvX, and \method{} across three recommendation models.
\method{} requires 1.23, 2.77, and 16.24 thousand seconds on DMF, NCF, and LightGCN, respectively, consistently lower than both comparison methods.
Together with the low-rank objective and the one-time caching of top-$K$ ranking anchors, these results demonstrate that \method{} remains computationally feasible across different recommendation architectures.

%% file: 6_conclusion.tex
\section{Conclusion}
This paper investigates continuous attribute unlearning in recommender systems, motivated by the finding that real-valued sensitive attributes can remain recoverable from user representations.
Existing discrete unlearning objectives are insufficient because eliminating class separability does not remove implicit continuous mappings, while directly disrupting these mappings may damage recommendation structures.
To address these challenges, we propose \method{}, a unified framework for continuous and discrete attribute unlearning.
\method{} suppresses attribute-induced local geometry through a kernelized objective and preserves ranking-critical structures through a recommendation-aware constraint.
Extensive experiments 
demonstrate the effectiveness of \method{} for both discrete and continuous attributes.
To the best of our knowledge, this work is the first to effectively perform CAIA in the recommendation setting, and \method{} stands as the first unified framework that accommodates both discrete and continuous attributes.
This opens up a new research direction for practical attribute unlearning in recommender systems.

%% file: ackonwledgements.tex
\section*{Acknowledgments}
This work was supported by the National Natural Science Foundation of China (No.~62402148).

%% file: appendix.tex
\appendix
\renewcommand{\thesection}{Appendix \Alph{section}}
\renewcommand{\thesubsection}{\Alph{section}.\arabic{subsection}}

\section{Motivating Illustrations}
\label{app:motivation}

\begin{figure*}[!t]
    \centering
    \begin{minipage}{\linewidth}
        \centering
        \includegraphics[width=\linewidth]{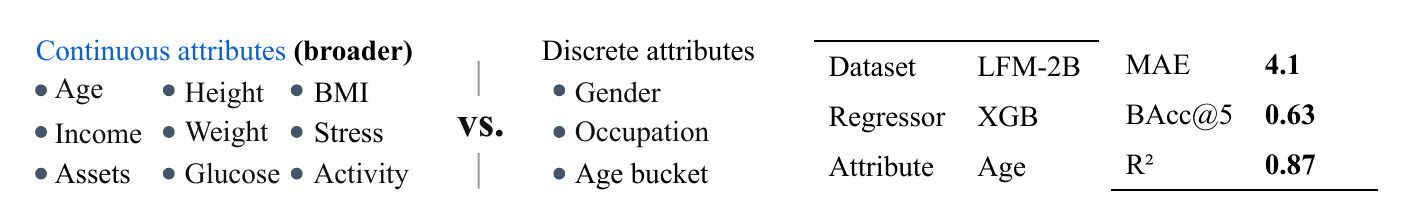}
    \end{minipage}
    \par
    \begin{minipage}{\linewidth}
        \centering
        \includegraphics[width=\linewidth]{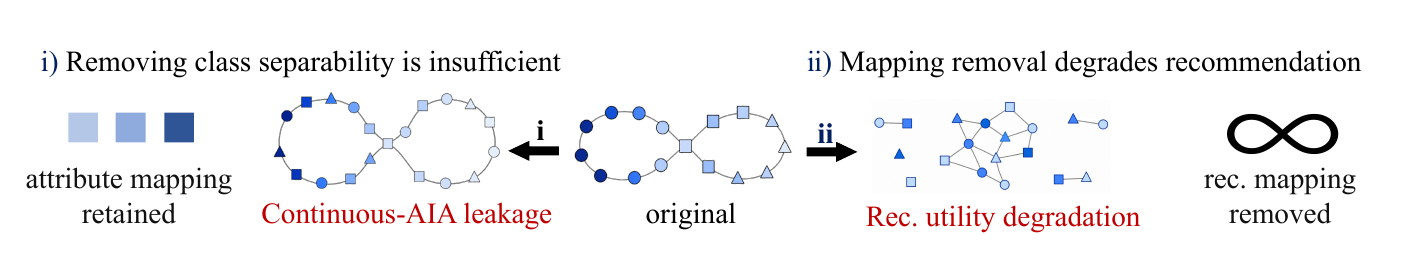}
    \end{minipage}
    \caption{Motivation for continuous attribute unlearning.
    (a) Continuous attributes cover broader privacy requirements and can be inferred from user representations.
    (b) Discrete attribute unlearning is insufficient because class-indistinguishable representations may still preserve continuous attribute-induced mappings, while directly disrupting such mappings can harm recommendation utility.}
    \label{fig:intro}
\end{figure*}

The attack panel in Figure~\ref{fig:intro}(a) reports \emph{BAcc@5},
which regards a prediction as correct if it falls within $\pm5$ units
of the true attribute value, and returns the resulting accuracy
ratio.

\section{Theoretical Details}
\label{app:proofs}

This section develops an erasure-module framework for continuous
attribute unlearning in recommender systems.
The framework freezes the original recommendation model and inserts
an erasure module after the user embedding layer.
The key challenge is to remove the local geometry induced by
continuous private attributes without destroying the
ranking-critical structure required for recommendation.

\paragraph{Erasure module framework.}
\label{sec:framework}
Given a trained recommendation model, let
$\mathbf{U}\in\mathbb{R}^{m\times d}$ be the user embedding matrix
produced by its embedding layer.
Instead of modifying the original model, we introduce an erasure
function $f(\cdot;\phi)$:
\begin{equation}
    \mathbf{U}^{\mathrm e}
    =
    f(\mathbf{U};\phi)
    \in
    \mathbb{R}^{m\times d}.
    \label{eq:erased-u}
\end{equation}
The erased representation $\mathbf{U}^{\mathrm e}$ replaces
$\mathbf{U}$ in subsequent recommendation computation.
When the unlearning request changes, only the erasure module is
updated or replaced, while the original recommendation model
remains fixed.

\paragraph{Continuous attribute geometry.}
\label{sec:continuous_geometry}
Let $\boldsymbol{a}_{i}\in\mathbb{R}^{q}$ denote the continuous
private attribute of user $i$.
Directly discretizing these values would introduce artificial
boundaries and may distort local attribute relations.
Thus, we encode the continuous attribute geometry by an attribute
kernel $\mathbf{K}^{a}\in\mathbb{R}^{m\times m}$:
\begin{equation}
    K^{a}_{il}
    =
    \kappa(\boldsymbol{a}_{i},\boldsymbol{a}_{l}),
    \label{eq:method-cont-kernel}
\end{equation}
where $\kappa(\cdot,\cdot)$ is a symmetric positive semi-definite
kernel satisfying $K^{a}_{ii}=1$.
In this work, we use the Gaussian kernel
\begin{equation}
    K^{a}_{il}
    =
    \exp
    \left(
    -
    \frac{\|\boldsymbol{a}_{i}-\boldsymbol{a}_{l}\|_{2}^{2}}
    {2\sigma^{2}}
    \right),
    \label{eq:method-gaussian-kernel}
\end{equation}
where $\sigma$ controls the neighborhood scale in the continuous
attribute space.
A larger $K^{a}_{il}$ means that users $i$ and $l$ are closer with
respect to the private attribute.
If two users have similar continuous attributes, their erased
embeddings should not remain predictably close, so the erasure
objective enlarges representation variation along the
neighborhoods emphasized by $\mathbf{K}^{a}$.

\paragraph{Kernelized attribute erasure.}
\label{sec:kernelized_erasure}
Let $\rho=d/(m\epsilon^{2})$.
The pairwise embedding geometry of the erased representation is
captured by $\mathbf{U}^{\mathrm e}(\mathbf{U}^{\mathrm e})^{\top}$.
Taking its Hadamard product with $\mathbf{K}^{a}$ emphasizes the
embedding correlations between users that are close in the
continuous attribute space.
We therefore define the kernelized rate distortion as
\begin{equation}
\mathcal{R}_{a}
\left(
\mathbf{U}^{\mathrm e},\epsilon \mid \mathbf{K}^{a}
\right)
=
\frac{1}{2}
\log\det
\left(
\mathbf{I}_{m}
+
\rho
\left(
\mathbf{U}^{\mathrm e}
(\mathbf{U}^{\mathrm e})^{\top}
\odot
\mathbf{K}^{a}
\right)
\right),
\label{eq:app_full_kernel_objective}
\end{equation}
where $\odot$ denotes the Hadamard product,
$\mathbf{U}^{\mathrm e}\in\mathbb{R}^{m\times d}$,
and $\mathbf{K}^{a}\in\mathbb{R}^{m\times m}$ is positive
semidefinite.
Maximizing Eq.~\eqref{eq:app_full_kernel_objective} increases the
local representation variation among users with similar continuous
attributes.
This weakens the continuous attribute geometry that an attacker can
exploit.

\paragraph{Normalization and boundedness.}
However, rate distortion is sensitive to representation scale.
Without normalization, Eq.~\eqref{eq:app_full_kernel_objective} can
be trivially increased by enlarging the embedding norm.
We therefore constrain the erased representation by
\begin{equation}
    \left\|
    \mathbf{U}^{\mathrm e}
    \right\|_{F}^{2}
    =
    m.
    \label{eq:method-norm}
\end{equation}
This constraint removes the trivial scale effect and makes the
erasure objective depend on representation geometry rather than
norm expansion.

\begin{lemma}[Bounded kernelized rate distortion]
\label{lem:kernel-bound}
Let $\mathbf{U}^{\mathrm e}\in\mathbb{R}^{m\times d}$ satisfy
$\|\mathbf{U}^{\mathrm e}\|_{F}^{2}=m$.
Let $\mathbf{K}^{a}\in\mathbb{R}^{m\times m}$ be a positive
semi-definite attribute kernel with $K^{a}_{ii}=1$.
Then, for any $\epsilon>0$,
\begin{equation}
    \mathcal{R}(\mathbf{U}^{\mathrm e},\epsilon)
    \leq
    \mathcal{R}_{a}(\mathbf{U}^{\mathrm e},\epsilon \mid \mathbf{K}^{a})
    \leq
    \frac{m}{2}
    \log
    \left(
    1+\frac{d}{m\epsilon^{2}}
    \right).
    \label{eq:method-kernel-bound}
\end{equation}
\end{lemma}

Lemma~\ref{lem:kernel-bound} justifies the kernelized erasure term.
The lower bound shows that this term captures at least the global
representation volume.
The upper bound shows that, after normalization, it cannot grow
without control.
Therefore, after normalization,
$\mathcal{R}_{a}(\mathbf{U}^{\mathrm e},\epsilon \mid \mathbf{K}^{a})$
is bounded and cannot be increased through trivial norm expansion,
providing a well-defined optimization criterion for disrupting
continuous attribute neighborhoods.

\paragraph{Spectral truncation.}
Let $\mathbf{K}^{a}=\mathbf{Q}\mathbf{\Lambda}\mathbf{Q}^{\top}$ with
eigenvalues
$\lambda_{1}\geq\lambda_{2}\geq\cdots\geq\lambda_{m}\geq 0$.
Retaining the leading $r$ eigencomponents gives
\begin{equation}
\mathbf{K}^{a}_{r}
=
\mathbf{Q}_{r}\mathbf{\Lambda}_{r}\mathbf{Q}_{r}^{\top}
=
\mathbf{B}_{r}\mathbf{B}_{r}^{\top},
\qquad
\mathbf{B}_{r}
=
\mathbf{Q}_{r}\mathbf{\Lambda}_{r}^{1/2}
\in\mathbb{R}^{m\times r},
\label{eq:app_kernel_factor}
\end{equation}
so that $\mathbf{0}\preceq\mathbf{K}^{a}_{r}\preceq\mathbf{K}^{a}$.

\paragraph{Row-wise Kronecker representation.}
Let $\boldsymbol{b}_{i}\in\mathbb{R}^{r}$ denote the vector whose
transpose is the $i$-th row of $\mathbf{B}_{r}$, and let
$\boldsymbol{z}_{i}
=
\boldsymbol{u}^{\mathrm e}_{i}\otimes\boldsymbol{b}_{i}\in\mathbb{R}^{dr}$
with
$\mathbf{Z}_{r}=[\boldsymbol{z}_{1},\ldots,\boldsymbol{z}_{m}]^{\top}\in\mathbb{R}^{m\times dr}$.
For any pair of users,
\begin{equation}
\left[
\mathbf{Z}_{r}\mathbf{Z}_{r}^{\top}
\right]_{ij}
=
\left[
\mathbf{U}^{\mathrm e}(\mathbf{U}^{\mathrm e})^{\top}
\right]_{ij}
\left[
\mathbf{K}^{a}_{r}
\right]_{ij},
\label{eq:app_kronecker_gram}
\end{equation}
and hence
$\mathbf{Z}_{r}\mathbf{Z}_{r}^{\top}
=
\mathbf{U}^{\mathrm e}(\mathbf{U}^{\mathrm e})^{\top}
\odot
\mathbf{K}^{a}_{r}$.
Applying Sylvester's determinant identity,
$\det(\mathbf{I}+\mathbf{A}\mathbf{B})=\det(\mathbf{I}+\mathbf{B}\mathbf{A})$,
to the rank-$r$ objective yields
\begin{equation}
\mathcal{R}_{r}
\left(
\mathbf{U}^{\mathrm e},\epsilon
\right)
=
\frac{1}{2}
\log\det
\left(
\mathbf{I}_{dr}
+
\rho
\mathbf{Z}_{r}^{\top}\mathbf{Z}_{r}
\right),
\label{eq:app_low_rank_feature_space}
\end{equation}
which is the scalable form used in the main paper.

\paragraph{Lower-bound property.}
Let $\mathbf{G}=\mathbf{U}^{\mathrm e}(\mathbf{U}^{\mathrm e})^{\top}$.
Because $\mathbf{G}\succeq\mathbf{0}$ and
$\mathbf{K}^{a}-\mathbf{K}^{a}_{r}\succeq\mathbf{0}$, the Schur
product theorem gives
$\mathbf{G}\odot(\mathbf{K}^{a}-\mathbf{K}^{a}_{r})\succeq\mathbf{0}$
and hence
$\mathbf{G}\odot\mathbf{K}^{a}_{r}\preceq\mathbf{G}\odot\mathbf{K}^{a}$.
Since $\log\det(\cdot)$ is monotone over positive-definite matrices
under the Loewner order,
\begin{equation}
\mathcal{R}_{r}
\leq
\mathcal{R}_{a},
\label{eq:app_lower_bound}
\end{equation}
so maximizing $\mathcal{R}_{r}$ maximizes a tractable lower bound of
the complete kernelized objective.

\paragraph{Approximation error.}
Let
$\mathbf{\Delta}_{r}=\mathbf{G}\odot(\mathbf{K}^{a}-\mathbf{K}^{a}_{r})$,
$\mathbf{C}_{r}=\mathbf{I}_{m}+\rho(\mathbf{G}\odot\mathbf{K}^{a}_{r})\succeq\mathbf{I}_{m}$,
and
$\mathbf{E}_{r}=\mathbf{K}^{a}-\mathbf{K}^{a}_{r}\preceq\lambda_{r+1}(\mathbf{K}^{a})\mathbf{I}_{m}$.
Using
$\log\det(\mathbf{I}+\mathbf{X})\leq\operatorname{tr}(\mathbf{X})$
for $\mathbf{X}\succeq\mathbf{0}$, together with the normalization
$\|\mathbf{U}^{\mathrm e}\|_{F}^{2}=m$ and $\rho=d/(m\epsilon^{2})$,
\begin{equation}
\begin{aligned}
0
&\leq
\mathcal{R}_{a}
\left(
\mathbf{U}^{\mathrm e},\epsilon\mid\mathbf{K}^{a}
\right)
-
\mathcal{R}_{r}
\left(
\mathbf{U}^{\mathrm e},\epsilon
\right)\\
&=
\frac{1}{2}
\log\det
\left(
\mathbf{I}_{m}
+
\rho
\mathbf{C}_{r}^{-1/2}
\mathbf{\Delta}_{r}
\mathbf{C}_{r}^{-1/2}
\right)\\
&\leq
\frac{\rho}{2}
\operatorname{tr}
\left(
\mathbf{\Delta}_{r}
\right)
\leq
\frac{d}{2\epsilon^{2}}
\lambda_{r+1}
\left(
\mathbf{K}^{a}
\right),
\end{aligned}
\label{eq:app_approximation_bound}
\end{equation}
with the convention $\lambda_{m+1}(\mathbf{K}^{a})=0$.
The truncation is exact once
$r\geq\operatorname{rank}(\mathbf{K}^{a})$, and the gap is small
whenever the discarded spectrum of the attribute kernel decays
rapidly.

\FloatBarrier
\section{Experimental Settings and Additional Results}
\label{app:experimental-settings}

\subsection{Dataset Preprocessing and Statistics}
\label{app:dataset-preprocessing}

Table~\ref{tab:app-dataset-summary} summarizes the dataset scale
before and after preprocessing, where the sparsity of the binary
user--item matrix is defined as
$1-|\mathcal{R}|/(|\mathcal{U}|\,|\mathcal{I}|)$.
Preprocessing removes users with missing or invalid target
attributes, restricts age-based datasets to users aged 16--45,
removes exact duplicate records, filters insufficiently active
users and items, and remaps identifiers.
Evaluation is leave-one-out with 99 sampled test negatives per user
(the latest positive for timestamped datasets), and KuaiRec defines
positive feedback by \texttt{watch\_ratio}$\geq1.0$.
Repeated LFM-2B plays of the same user--track pair are aggregated
into binary implicit feedback.

\begin{table*}[!t]
    \centering
    \setlength{\tabcolsep}{3.2pt}
    \small
    \begin{tabular}{lrrrrrrrrrr}
        \toprule
        \multirow{2}{*}{Dataset}
        & \multicolumn{3}{c}{Before preprocessing}
        & \multicolumn{3}{c}{After preprocessing}
        & \multicolumn{3}{c}{Retention (\%)}
        & \multirow{2}{*}{Sparsity (\%)}\\
        \cmidrule(lr){2-4}\cmidrule(lr){5-7}\cmidrule(lr){8-10}
        & Users & Items & Interactions
        & Users & Items & \makecell{Binary\\interactions}
        & Users & Items & Interactions &\\
        \midrule
        ML-100K
        & 943 & 1,682 & 100,000
        & 736 & 1,636 & 81,253
        & 78.049 & 97.265 & 81.253 & 93.252\\
        LFM-2B
        & 15,258 & 4,082,530 & --
        & 9,956 & 705,670 & 7,102,483
        & 65.251 & 17.285 & -- & 99.899\\
        Last.fm-360K
        & 358,868 & 160,112 & 17,535,655
        & 116,736 & 10,671 & 5,764,514
        & 32.529 & 6.665 & 32.873 & 99.537\\
        KuaiRec
        & 1,411 & 3,327 & 4,676,570
        & 1,365 & 3,327 & 1,419,366
        & 96.740 & 100.000 & 30.351 & 68.746\\
        \bottomrule
    \end{tabular}
    \caption{Dataset scale before and after preprocessing.
    Retention reports the percentage of users, items, and
    interactions retained from the corresponding raw input.
    The before-preprocessing counts include valid records after
    joining the interaction and profile files. After preprocessing,
    interactions and sparsity are consistently calculated from the
    binary user--item matrix.}
    \label{tab:app-dataset-summary}
\end{table*}

\subsection{Implementation Details}
\label{app:implementation-details}

\paragraph{Environment.}
All experiments ran on Ubuntu 22.04 with one NVIDIA GeForce RTX 5090
GPU (32 GB), a 16-vCPU Intel Xeon Gold 6459C processor, and 92 GB of
system memory, using Python 3.12, PyTorch 2.8.0, CUDA 12.8, XGBoost
2.1.2, and scikit-learn 1.5.2.

\paragraph{Recommender backbones.}
We follow the original DMF, NCF, and LightGCN implementations for
implicit-feedback recommendation;
Table~\ref{tab:app-backbone-config} lists their training
configurations. Negatives are resampled at the beginning of each
epoch, each held-out positive is ranked against 99 sampled negatives,
and no patience-based early stopping is used.

\begin{table*}[!t]
    \centering
    \begin{tabular}{lrrrrll}
        \toprule
        Backbone & Dimension & Epochs & Learning rate & Batch size
        & Optimizer & Objective\\
        \midrule
        DMF & 32 & 20 & $10^{-3}$ & 256 & Adam
        & Binary cross-entropy\\
        NCF & 32 & 20 & $10^{-3}$ & 256 & Adam
        & Binary cross-entropy\\
        LightGCN & 64 & 200 & $10^{-3}$ & 256 & Adam
        & BPR loss\\
        \bottomrule
    \end{tabular}
    \caption{Training configurations of the recommender
    backbones.}
    \label{tab:app-backbone-config}
\end{table*}

\paragraph{Erasure module.}
The erasure function is a three-layer MLP whose hidden and output
widths equal the user-embedding dimension, with $\tanh$ hidden
activations, no residual connection, and weight matrices initialized
to the identity plus zero-mean Gaussian perturbations with standard
deviation $10^{-3}$.
Only the erasure parameters $\phi$ are updated with the single
objective $\mathcal{L}_{\mathrm{unl}}+\lambda\mathcal{L}_{\mathrm{rec}}$.
We use one shared hyperparameter configuration for all datasets and
backbones, as reported in Table~\ref{tab:app-erasure-config}.

\begin{table}[!t]
    \centering
    \small
    \begin{tabular}{lr}
        \toprule
        Setting & Value\\
        \midrule
        Number of linear layers & 3\\
        Hidden/output width & Embedding dimension $d$\\
        Hidden activation & $\tanh$\\
        Residual connection & No\\
        Erasure optimizer & SGD\\
        Erasure step size & $0.1$\\
        Optimization epochs & 40\\
        Ranking anchors $K$ & $20$\\
        Balance weight $\lambda$ & $0.125$\\
        Low-rank dimension $r$ & $4$\\
        Distortion scale $\epsilon$ & $0.4$\\
        Kernel bandwidth $\sigma$ & $1.0$\\
        \bottomrule
    \end{tabular}
    \caption{Configuration of the erasure module and its
    optimization.}
    \label{tab:app-erasure-config}
\end{table}

\paragraph{Seeds.}
The preprocessing and attack-sampling seed is fixed to 42 and shared
by all methods. Training is independently repeated over ten seeds
$\{42,43,\ldots,51\}$, with the same seed used within each run for
the original recommender, \method{}, and all baselines; we seed
Python, NumPy, PyTorch, and all CUDA devices, and report the mean
and standard deviation over the ten runs.

\paragraph{Attribute-inference attacks.}
Discrete and continuous attacks use five-fold stratified
cross-validation (80\% training and 20\% testing per fold, macro
averaging), with classes downsampled to the smallest class using
seed 42. Discrete attacks use an MLP classifier (one 100-unit ReLU
hidden layer, Adam, learning rate $10^{-3}$, L2 coefficient 1.0, at
most 500 iterations) and an XGBoost classifier (50 estimators,
maximum depth 4, learning rate 0.5, histogram-based construction, L2
coefficient 1). Continuous attacks use the corresponding MLP and XGBoost
regressors, where the XGBoost regressor adopts the squared-error
objective and the same tree configuration as the classifier;
continuous leakage is measured by MAE and the calibrated NMAE
defined in Appendix~D.

\paragraph{Balanced discretization.}
For BAcc and F1 evaluation, continuous targets and predictions are
mapped into three approximately balanced classes;
Table~\ref{tab:app-balanced-bins} lists the fixed boundaries.

\begin{table*}[!t]
    \centering
    \begin{tabular}{llccc}
        \toprule
        Dataset & Attribute & Class 0 & Class 1 & Class 2\\
        \midrule
        ML-100K & Age & $a\leq25$ & $25<a\leq33$ & $a>33$\\
        LFM-2B & Age & $a\leq22$ & $22<a\leq26$ & $a>26$\\
        Last.fm-360K & Age & $a\leq21$ & $21<a\leq25$ & $a>25$\\
        KuaiRec & Phone price & $p\leq999$ & $999<p\leq1799$
        & $p>1799$\\
        \bottomrule
    \end{tabular}
    \caption{Class boundaries used to discretize continuous
    sensitive attributes for BAcc and F1 evaluation.}
    \label{tab:app-balanced-bins}
\end{table*}

\paragraph{Baselines.}
All baselines use the same backbones, datasets, splits, negative
samples, seeds, and evaluation protocol as \method{}; their
method-specific hyperparameters follow the original papers and
official implementations.

\subsection{Recommendation Performance at Additional Cutoffs}
\label{app:additional-cutoffs}

Tables~\ref{tab:app-rec-ml100k}--\ref{tab:app-rec-kuairec} extend
the recommendation evaluation of the main paper to
$k\in\{5,15,20\}$, repeating the $k=10$ results for direct
comparison.

\begin{table*}[!t]
    \centering
    \setlength{\tabcolsep}{3.0pt}
    \small
    \begin{tabular}{ll cccccccc}
        \toprule
        Model & Method & HR@5 & NDCG@5 & HR@10 & NDCG@10
        & HR@15 & NDCG@15 & HR@20 & NDCG@20\\
        \midrule
        \multirow{5}{*}{DMF} & Original & 0.094 & 0.068 & 0.152 & 0.084 & 0.200 & 0.097 & 0.241 & 0.101 \\
         & D2D & \textbf{0.101} & 0.065 & \textbf{0.153} & 0.081 & 0.201 & \textbf{0.098} & \textbf{0.252} & \textbf{0.108} \\
         & PAU & 0.095 & 0.056 & 0.148 & 0.073 & 0.200 & 0.086 & 0.238 & 0.089 \\
         & AdvX & 0.079 & 0.048 & 0.126 & 0.059 & 0.173 & 0.065 & 0.194 & 0.067 \\
         & \method{} & 0.092 & \textbf{0.069} & 0.149 & \textbf{0.084} & \textbf{0.207} & 0.094 & 0.238 & 0.100 \\
        \midrule
        \multirow{5}{*}{NCF} & Original & 0.097 & 0.066 & 0.161 & 0.083 & 0.224 & 0.098 & 0.251 & 0.104 \\
         & D2D & 0.100 & 0.061 & 0.156 & 0.080 & 0.203 & \textbf{0.092} & 0.244 & \textbf{0.102} \\
         & PAU & 0.094 & \textbf{0.066} & 0.152 & 0.079 & 0.192 & 0.090 & 0.219 & 0.094 \\
         & AdvX & 0.084 & 0.047 & 0.127 & 0.062 & 0.169 & 0.070 & 0.197 & 0.077 \\
         & \method{} & \textbf{0.106} & 0.060 & \textbf{0.158} & \textbf{0.080} & \textbf{0.205} & 0.089 & \textbf{0.253} & 0.093 \\
        \midrule
        \multirow{5}{*}{LightGCN} & Original & 0.113 & 0.063 & 0.169 & 0.083 & 0.232 & 0.095 & 0.263 & 0.101 \\
         & D2D & \textbf{0.102} & 0.063 & 0.162 & 0.075 & 0.219 & 0.088 & \textbf{0.274} & 0.093 \\
         & PAU & 0.097 & 0.063 & 0.161 & 0.081 & \textbf{0.224} & 0.095 & 0.251 & \textbf{0.104} \\
         & AdvX & 0.091 & 0.053 & 0.138 & 0.063 & 0.177 & 0.076 & 0.218 & 0.081 \\
         & \method{} & 0.101 & \textbf{0.066} & \textbf{0.165} & \textbf{0.081} & 0.214 & \textbf{0.095} & 0.261 & 0.102 \\
        \bottomrule
    \end{tabular}
    \caption{Recommendation performance on ML-100K across ranking
    cutoffs. \textbf{Bold} marks the best result excluding Original.}
    \label{tab:app-rec-ml100k}
\end{table*}

\begin{table*}[!t]
    \centering
    \setlength{\tabcolsep}{3.0pt}
    \small
    \begin{tabular}{ll cccccccc}
        \toprule
        Model & Method & HR@5 & NDCG@5 & HR@10 & NDCG@10
        & HR@15 & NDCG@15 & HR@20 & NDCG@20\\
        \midrule
        \multirow{5}{*}{DMF} & Original & 0.014 & 0.008 & 0.021 & 0.010 & 0.029 & 0.011 & 0.036 & 0.012 \\
         & D2D & 0.009 & 0.005 & 0.015 & 0.007 & 0.020 & 0.008 & 0.025 & 0.009 \\
         & PAU & \textbf{0.012} & 0.007 & \textbf{0.018} & \textbf{0.010} & 0.023 & \textbf{0.012} & \textbf{0.029} & \textbf{0.013} \\
         & AdvX & 0.010 & 0.007 & 0.016 & 0.008 & 0.021 & 0.009 & 0.024 & 0.010 \\
         & \method{} & 0.011 & \textbf{0.007} & 0.017 & 0.009 & \textbf{0.023} & 0.010 & 0.028 & 0.011 \\
        \midrule
        \multirow{5}{*}{NCF} & Original & 0.017 & 0.011 & 0.029 & 0.014 & 0.040 & 0.016 & 0.048 & 0.017 \\
         & D2D & 0.013 & 0.008 & 0.020 & 0.010 & 0.025 & 0.011 & 0.029 & 0.012 \\
         & PAU & 0.016 & 0.007 & 0.024 & 0.010 & 0.030 & 0.011 & 0.034 & 0.012 \\
         & AdvX & 0.014 & 0.009 & 0.022 & 0.011 & 0.028 & 0.013 & 0.032 & 0.015 \\
         & \method{} & \textbf{0.016} & \textbf{0.011} & \textbf{0.026} & \textbf{0.014} & \textbf{0.034} & \textbf{0.016} & \textbf{0.038} & \textbf{0.017} \\
        \midrule
        \multirow{5}{*}{LightGCN} & Original & 0.019 & 0.014 & 0.032 & 0.018 & 0.044 & 0.021 & 0.052 & 0.023 \\
         & D2D & 0.019 & 0.011 & 0.029 & 0.013 & 0.036 & 0.016 & 0.041 & 0.017 \\
         & PAU & \textbf{0.020} & 0.013 & 0.031 & 0.015 & 0.040 & 0.017 & 0.045 & 0.019 \\
         & AdvX & 0.014 & 0.010 & 0.024 & 0.012 & 0.032 & 0.014 & 0.038 & 0.015 \\
         & \method{} & 0.019 & \textbf{0.013} & \textbf{0.031} & \textbf{0.016} & \textbf{0.042} & \textbf{0.018} & \textbf{0.048} & \textbf{0.019} \\
        \bottomrule
    \end{tabular}
    \caption{Recommendation performance on LFM-2B across ranking
    cutoffs. \textbf{Bold} marks the best result excluding Original.}
    \label{tab:app-rec-lfm2b}
\end{table*}

\begin{table*}[!t]
    \centering
    \setlength{\tabcolsep}{3.0pt}
    \small
    \begin{tabular}{ll cccccccc}
        \toprule
        Model & Method & HR@5 & NDCG@5 & HR@10 & NDCG@10
        & HR@15 & NDCG@15 & HR@20 & NDCG@20\\
        \midrule
        \multirow{5}{*}{DMF} & Original & 0.074 & 0.043 & 0.112 & 0.056 & 0.149 & 0.064 & 0.176 & 0.071 \\
         & D2D & 0.068 & 0.039 & 0.105 & 0.049 & 0.138 & 0.056 & 0.171 & 0.060 \\
         & PAU & 0.068 & 0.039 & 0.104 & 0.049 & \textbf{0.141} & 0.058 & \textbf{0.174} & 0.060 \\
         & AdvX & 0.062 & 0.033 & 0.096 & 0.044 & 0.123 & 0.049 & 0.148 & 0.051 \\
         & \method{} & \textbf{0.069} & \textbf{0.041} & \textbf{0.110} & \textbf{0.053} & 0.139 & \textbf{0.062} & 0.170 & \textbf{0.066} \\
        \midrule
        \multirow{5}{*}{NCF} & Original & 0.067 & 0.042 & 0.104 & 0.054 & 0.135 & 0.062 & 0.161 & 0.064 \\
         & D2D & \textbf{0.065} & 0.040 & 0.103 & 0.050 & 0.143 & 0.056 & 0.164 & 0.062 \\
         & PAU & 0.062 & \textbf{0.043} & 0.101 & \textbf{0.054} & 0.131 & \textbf{0.062} & 0.153 & \textbf{0.064} \\
         & AdvX & 0.058 & 0.030 & 0.088 & 0.037 & 0.122 & 0.042 & 0.140 & 0.046 \\
         & \method{} & 0.064 & 0.038 & \textbf{0.106} & 0.051 & \textbf{0.145} & 0.057 & \textbf{0.182} & 0.058 \\
        \midrule
        \multirow{5}{*}{LightGCN} & Original & 0.061 & 0.041 & 0.096 & 0.050 & 0.130 & 0.060 & 0.156 & 0.065 \\
         & D2D & \textbf{0.060} & 0.037 & \textbf{0.092} & 0.049 & 0.121 & 0.051 & \textbf{0.144} & 0.057 \\
         & PAU & 0.056 & 0.039 & 0.092 & 0.048 & \textbf{0.123} & 0.055 & 0.143 & 0.058 \\
         & AdvX & 0.047 & 0.028 & 0.073 & 0.037 & 0.092 & 0.042 & 0.111 & 0.046 \\
         & \method{} & 0.057 & \textbf{0.040} & 0.091 & \textbf{0.049} & 0.121 & \textbf{0.057} & 0.139 & \textbf{0.058} \\
        \bottomrule
    \end{tabular}
    \caption{Recommendation performance on Last.fm-360K across
    ranking cutoffs. \textbf{Bold} marks the best result excluding Original.}
    \label{tab:app-rec-lastfm}
\end{table*}

\begin{table*}[!t]
    \centering
    \setlength{\tabcolsep}{3.0pt}
    \small
    \begin{tabular}{ll cccccccc}
        \toprule
        Model & Method & HR@5 & NDCG@5 & HR@10 & NDCG@10
        & HR@15 & NDCG@15 & HR@20 & NDCG@20\\
        \midrule
        \multirow{5}{*}{DMF} & Original & 0.275 & 0.103 & 0.443 & 0.123 & 0.615 & 0.140 & 0.741 & 0.143 \\
         & D2D & 0.269 & 0.082 & 0.401 & 0.109 & 0.508 & 0.124 & 0.577 & 0.133 \\
         & PAU & \textbf{0.288} & 0.090 & \textbf{0.437} & 0.116 & 0.591 & 0.132 & \textbf{0.711} & \textbf{0.145} \\
         & AdvX & 0.209 & 0.080 & 0.331 & 0.096 & 0.414 & 0.107 & 0.493 & 0.109 \\
         & \method{} & 0.261 & \textbf{0.094} & 0.435 & \textbf{0.122} & \textbf{0.596} & \textbf{0.141} & 0.677 & 0.143 \\
        \midrule
        \multirow{5}{*}{NCF} & Original & 0.308 & 0.106 & 0.496 & 0.128 & 0.670 & 0.156 & 0.753 & 0.173 \\
         & D2D & \textbf{0.297} & 0.082 & 0.443 & 0.101 & 0.607 & 0.122 & 0.729 & 0.132 \\
         & PAU & 0.283 & 0.090 & 0.472 & 0.120 & 0.613 & \textbf{0.146} & 0.738 & 0.151 \\
         & AdvX & 0.229 & 0.078 & 0.347 & 0.096 & 0.482 & 0.110 & 0.602 & 0.114 \\
         & \method{} & 0.295 & \textbf{0.102} & \textbf{0.484} & \textbf{0.128} & \textbf{0.621} & 0.145 & \textbf{0.746} & \textbf{0.163} \\
        \midrule
        \multirow{5}{*}{LightGCN} & Original & 0.285 & 0.108 & 0.452 & 0.128 & 0.572 & 0.147 & 0.698 & 0.158 \\
         & D2D & 0.248 & 0.087 & 0.400 & 0.109 & 0.526 & 0.121 & 0.650 & 0.124 \\
         & PAU & 0.274 & 0.091 & \textbf{0.442} & 0.114 & 0.605 & 0.130 & \textbf{0.688} & 0.132 \\
         & AdvX & 0.230 & 0.083 & 0.360 & 0.103 & 0.480 & 0.116 & 0.571 & 0.129 \\
         & \method{} & \textbf{0.277} & \textbf{0.097} & 0.440 & \textbf{0.126} & \textbf{0.611} & \textbf{0.147} & 0.687 & \textbf{0.150} \\
        \bottomrule
    \end{tabular}
    \caption{Recommendation performance on KuaiRec across ranking
    cutoffs. \textbf{Bold} marks the best result excluding Original.}
    \label{tab:app-rec-kuairec}
\end{table*}

\subsection{Continuous Attribute Inference with an MLP Attacker}
\label{app:mlp-attacker}

Table~\ref{tab:app-mlp-attack} replaces the XGBoost attacker of the
main paper with an MLP attacker under the same data split, erased
embeddings, and target attributes. The MLP attacker is generally
slightly weaker than XGBoost, and the relative comparison among
methods remains consistent with the main results.

\begin{table*}[!t]
    \centering
    \setlength{\tabcolsep}{3.0pt}
    \small
    \begin{tabular}{ll ccc ccc ccc}
        \toprule
        \multirow{2}{*}{Dataset} & \multirow{2}{*}{Method}
        & \multicolumn{3}{c}{DMF}
        & \multicolumn{3}{c}{NCF}
        & \multicolumn{3}{c}{LightGCN}\\
        \cmidrule(lr){3-5}\cmidrule(lr){6-8}\cmidrule(lr){9-11}
        & & NMAE$\uparrow$ & BAcc$\downarrow$ & F1$\downarrow$
        & NMAE$\uparrow$ & BAcc$\downarrow$ & F1$\downarrow$
        & NMAE$\uparrow$ & BAcc$\downarrow$ & F1$\downarrow$\\
        \midrule
        \multirow{5}{*}{ML-100K}
        & Original & 0.125&0.639&0.607 & 0.140&0.553&0.548 & 0.122&0.552&0.589\\
        & D2D      & 0.226&\textbf{0.321}&\textbf{0.325} & 0.213&0.373&0.382 & 0.194&0.394&0.396\\
        & PAU      & 0.158&0.459&0.468 & 0.181&0.459&0.385 & 0.154&0.400&0.491\\
        & AdvX     & 0.146&0.569&0.564 & 0.109&0.397&0.590 & 0.144&0.344&0.591\\
        & \method{}& \textbf{0.305}&0.338&0.326 & \textbf{0.273}&\textbf{0.340}&\textbf{0.338} & \textbf{0.245}&\textbf{0.336}&\textbf{0.336}\\
        \midrule
        \multirow{5}{*}{LFM-2B}
        & Original & 0.134&0.676&0.566 & 0.160&0.398&0.348 & 0.150&0.382&0.325\\
        & D2D      & 0.267&\textbf{0.331}&0.330 & 0.247&\textbf{0.318}&0.333 & 0.218&0.344&0.376\\
        & PAU      & 0.164&0.462&\textbf{0.323} & 0.159&0.429&\textbf{0.238} & 0.186&0.397&0.341\\
        & AdvX     & 0.142&0.588&0.474 & 0.163&0.390&0.331 & 0.173&0.398&\textbf{0.324}\\
        & \method{}& \textbf{0.272}&0.340&0.338 & \textbf{0.313}&0.332&0.326 & \textbf{0.330}&\textbf{0.336}&0.332\\
        \midrule
        \multirow{5}{*}{Last.fm-360K}
        & Original & 0.136&0.526&0.529 & 0.135&0.502&0.510 & 0.136&0.516&0.520\\
        & D2D      & 0.214&0.414&\textbf{0.325} & 0.156&0.428&0.393 & 0.149&0.490&0.461\\
        & PAU      & 0.110&0.547&0.548 & 0.160&0.465&0.408 & 0.179&0.485&0.411\\
        & AdvX     & 0.209&0.373&0.345 & 0.143&0.458&0.462 & 0.117&0.563&0.558\\
        & \method{}& \textbf{0.275}&\textbf{0.330}&0.328 & \textbf{0.409}&\textbf{0.330}&\textbf{0.326} & \textbf{0.371}&\textbf{0.326}&\textbf{0.334}\\
        \midrule
        \multirow{5}{*}{KuaiRec}
        & Original & 0.119&0.586&0.524 & 0.142&0.526&0.483 & 0.227&0.431&0.417\\
        & D2D      & \textbf{0.279}&0.347&0.350 & 0.192&0.375&0.389 & \textbf{0.448}&\textbf{0.328}&\textbf{0.306}\\
        & PAU      & 0.137&0.464&0.352 & 0.108&0.445&0.454 & 0.139&0.422&0.419\\
        & AdvX     & 0.110&0.580&0.514 & 0.141&0.485&0.486 & 0.205&0.434&0.396\\
        & \method{}& 0.263&\textbf{0.330}&\textbf{0.326} & \textbf{0.313}&\textbf{0.336}&\textbf{0.326} & 0.335&0.332&0.340\\
        \bottomrule
    \end{tabular}
    \caption{Continuous attribute inference with an MLP attacker.
    NMAE evaluates continuous prediction error, while BAcc and F1
    are computed using the same three approximately balanced
    quantile bins as in the
    main paper. \textbf{Bold} marks the best result excluding
    Original.}
    \label{tab:app-mlp-attack}
\end{table*}

\subsection{Ablation of Recommendation Preservation}
\label{app:preservation-ablation}

Three variants share the same attribute-geometry erasure objective:
\emph{Erasure Only} removes the recommendation-preservation term;
\emph{Global Geometry} instead preserves the normalized user--user
Gram matrix
\begin{equation}
\mathcal{L}_{\mathrm{global}}
=
\left\|
\frac{
\mathbf{U}^{\mathrm e}(\mathbf{U}^{\mathrm e})^{\top}
}{
\left\|
\mathbf{U}^{\mathrm e}(\mathbf{U}^{\mathrm e})^{\top}
\right\|_{F}
}
-
\frac{
\mathbf{U}\mathbf{U}^{\top}
}{
\left\|
\mathbf{U}\mathbf{U}^{\top}
\right\|_{F}
}
\right\|_{F}^{2};
\label{eq:app-global-preservation}
\end{equation}
and \emph{Full \method{}} preserves the hidden representations of
the original top-$K$ recommendation anchors with NDCG-aware
weights.
All variants use the same hyperparameters, data partitions,
initialization seeds, and training budgets, and
Table~\ref{tab:app-preservation-ablation} reports the mean and
standard deviation over ten runs.

\begin{table*}[!t]
    \centering
    \setlength{\tabcolsep}{2.6pt}
    \small
    \begin{tabular}{ll ccccc}
        \toprule
        \makecell{Dataset /\\Model} & \makecell{Preservation\\Strategy}
        & NMAE$\uparrow$ & BAcc$\downarrow$ & F1$\downarrow$
        & HR@10$\uparrow$ & NDCG@10$\uparrow$\\
        \midrule
        \multirow{4}{*}{ML-100K / NCF}
        & Original
        & $0.114{\pm}0.004$ & $0.581{\pm}0.012$
        & $0.576{\pm}0.014$ & $0.161{\pm}0.003$
        & $0.083{\pm}0.002$\\
        & Erasure Only
        & $\mathbf{0.462{\pm}0.021}$ & $0.335{\pm}0.008$
        & $0.337{\pm}0.009$ & $0.073{\pm}0.006$
        & $0.036{\pm}0.004$\\
        & Global Geometry
        & $0.139{\pm}0.007$ & $0.548{\pm}0.015$
        & $0.539{\pm}0.017$ & $0.151{\pm}0.004$
        & $0.076{\pm}0.003$\\
        & Full \method{}
        & $0.267{\pm}0.007$ & $\mathbf{0.333{\pm}0.006}$
        & $\mathbf{0.332{\pm}0.007}$ & $\mathbf{0.158{\pm}0.003}$
        & $\mathbf{0.080{\pm}0.002}$\\
        \midrule
        \multirow{4}{*}{ML-100K / LightGCN}
        & Original
        & $0.114{\pm}0.004$ & $0.564{\pm}0.013$
        & $0.601{\pm}0.015$ & $0.169{\pm}0.003$
        & $0.083{\pm}0.002$\\
        & Erasure Only
        & $\mathbf{0.388{\pm}0.019}$ & $0.340{\pm}0.009$
        & $\mathbf{0.345{\pm}0.010}$ & $0.071{\pm}0.007$
        & $0.034{\pm}0.004$\\
        & Global Geometry
        & $0.126{\pm}0.006$ & $0.531{\pm}0.014$
        & $0.560{\pm}0.016$ & $0.157{\pm}0.004$
        & $0.077{\pm}0.003$\\
        & Full \method{}
        & $0.249{\pm}0.007$ & $\mathbf{0.333{\pm}0.006}$
        & $0.350{\pm}0.008$ & $\mathbf{0.165{\pm}0.003}$
        & $\mathbf{0.081{\pm}0.002}$\\
        \midrule
        \multirow{4}{*}{Last.fm-360K / NCF}
        & Original
        & $0.121{\pm}0.003$ & $0.530{\pm}0.011$
        & $0.522{\pm}0.012$ & $0.104{\pm}0.002$
        & $0.054{\pm}0.001$\\
        & Erasure Only
        & $\mathbf{0.491{\pm}0.024}$ & $0.334{\pm}0.007$
        & $0.335{\pm}0.008$ & $0.046{\pm}0.004$
        & $0.024{\pm}0.003$\\
        & Global Geometry
        & $0.153{\pm}0.008$ & $0.481{\pm}0.013$
        & $0.472{\pm}0.014$ & $0.099{\pm}0.003$
        & $0.049{\pm}0.002$\\
        & Full \method{}
        & $0.405{\pm}0.008$ & $\mathbf{0.332{\pm}0.005}$
        & $\mathbf{0.332{\pm}0.006}$ & $\mathbf{0.106{\pm}0.002}$
        & $\mathbf{0.051{\pm}0.001}$\\
        \midrule
        \multirow{4}{*}{Last.fm-360K / LightGCN}
        & Original
        & $0.113{\pm}0.003$ & $0.548{\pm}0.012$
        & $0.548{\pm}0.013$ & $0.096{\pm}0.002$
        & $0.050{\pm}0.001$\\
        & Erasure Only
        & $0.273{\pm}0.017$ & $0.341{\pm}0.010$
        & $0.344{\pm}0.011$ & $0.041{\pm}0.004$
        & $0.021{\pm}0.002$\\
        & Global Geometry
        & $0.125{\pm}0.006$ & $0.519{\pm}0.014$
        & $0.514{\pm}0.015$ & $0.086{\pm}0.003$
        & $0.044{\pm}0.002$\\
        & Full \method{}
        & $\mathbf{0.365{\pm}0.008}$ & $\mathbf{0.336{\pm}0.006}$
        & $\mathbf{0.341{\pm}0.007}$ & $\mathbf{0.091{\pm}0.002}$
        & $\mathbf{0.047{\pm}0.001}$\\
        \bottomrule
    \end{tabular}
    \caption{Ablation of recommendation-preservation strategies
    under a shared fixed hyperparameter configuration.
    \textbf{Bold} marks the best result excluding Original.}
    \label{tab:app-preservation-ablation}
\end{table*}

\subsection{Hyperparameter Sensitivity}
\label{app:hyperparameter-sensitivity}

\begin{figure*}[!t]
    \centering
    \includegraphics[width=\textwidth]{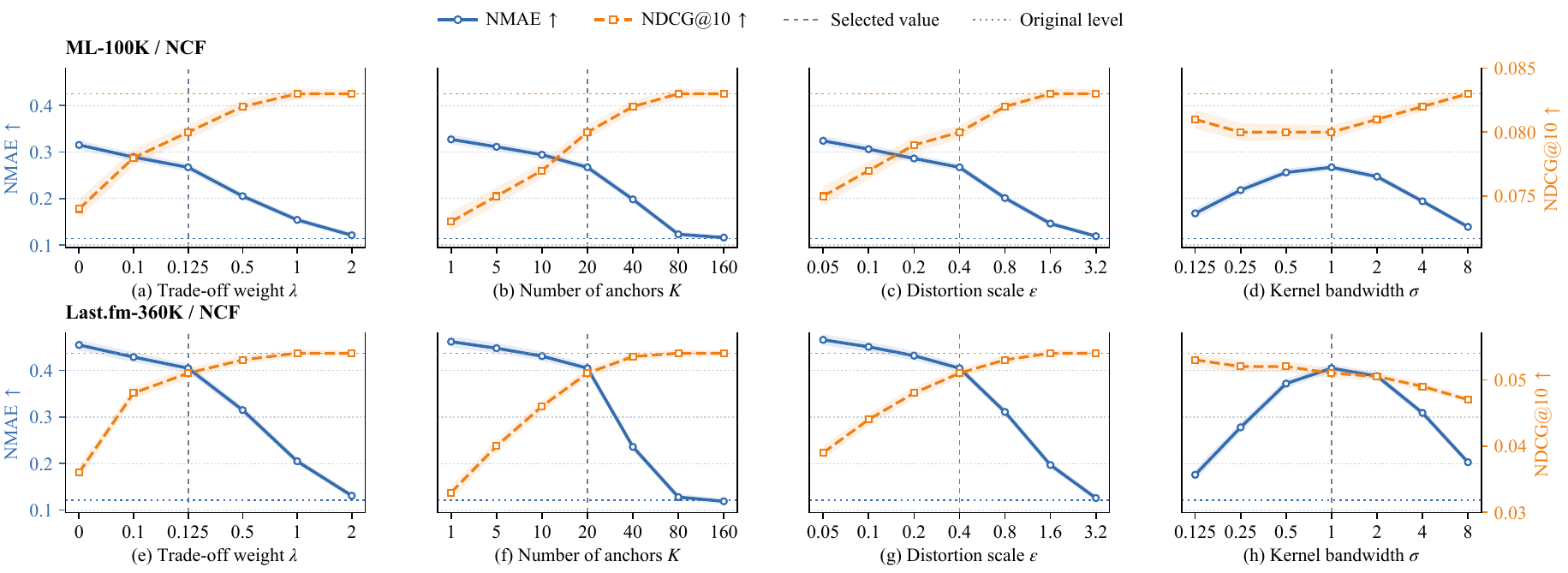}
    \caption{Hyperparameter sensitivity of \method{} on
    ML-100K and Last.fm-360K with NCF. NMAE measures continuous
    attribute protection and NDCG@10 measures recommendation
    utility. Horizontal dotted lines denote the dataset-specific
    Original model, and vertical dashed lines denote the selected
    values.}
    \label{fig:app-sensitivity}
\end{figure*}

Figure~\ref{fig:app-sensitivity} studies the sensitivity of
\method{} on ML-100K and Last.fm-360K with NCF, reporting NMAE for
continuous attribute protection and NDCG@10 for recommendation
utility; the horizontal dotted lines mark the Original model and
the vertical dashed lines mark the selected values. Increasing
$\lambda$, $K$, or $\epsilon$ progressively restricts the
unlearning update and moves both metrics toward their Original
levels, whereas an excessively small or large kernel bandwidth
$\sigma$ weakens attribute proximity or locality; the selected
values lie in the transition region that balances both objectives.

\section{NMAE Calibration}
\label{app:nmae}

Let $\mathcal{D}_{\mathrm{target}}$ denote the attack target split.
The no-information reference is the MAE of a target-set median
predictor $\widetilde{a}\in\operatorname{Med}(a)$,
\begin{equation}
\mathrm{MAE}_{\mathrm{med}}
=
\frac{1}{|\mathcal{D}_{\mathrm{target}}|}
\sum_{i\in\mathcal{D}_{\mathrm{target}}}
|a_i-\widetilde{a}|,
\label{eq:mae_median}
\end{equation}
and the calibrated metric used in the main text is
\begin{equation}
\begin{aligned}
\mathrm{NMAE}
&=
0.25\,
\frac{\mathrm{MAE}_{\mathrm{attack}}}{\mathrm{MAE}_{\mathrm{med}}},
\\
\mathrm{MAE}_{\mathrm{attack}}
&=
\frac{1}{|\mathcal{D}_{\mathrm{target}}|}
\sum_{i\in\mathcal{D}_{\mathrm{target}}}
|a_i-\widehat{a}_i|.
\end{aligned}
\label{eq:nmae}
\end{equation}
The median predictor is the strongest no-information attacker under
MAE, so the ratio measures the empirical advantage of the evaluated
attacker over it, rescaled so that the no-information reference
corresponds to $0.25$ per the reading rule in the main text.